\documentclass[11pt,a4paper]{article}
\usepackage{jheppub}
\usepackage{mathtools}
\usepackage{bm}
\allowdisplaybreaks

\newcommand{\mpl}{M_{\rm Pl}}

\newcommand{\dd}{\mathrm{d}}

\newcommand{\hard}{\mathrm{enh}}
\newcommand{\fnl}{f_{\rm NL}}
\newcommand{\tc}[1]{\widetilde C_{#1}}
\newcommand{\oo}{\mathcal O}

\title{Bootstrapping the leading scalar bispectrum From flat-space amplitudes in Horndeski power-law inflation}

\author[a,b,c,1]{Yulia A. Ageeva}
\author[a,c,2]{and Maxim A. Stepanov}

\affiliation[a]{Institute for Nuclear Research of the Russian Academy of
  Sciences, 60th October Anniversary Prospect, 7a, 117312 Moscow, Russia}
\affiliation[b]{Institute for Theoretical and Mathematical Physics,
  M.V. Lomonosov Moscow State University, Leninskie Gory 1, 119991
  Moscow, Russia}
\affiliation[c]{Department of Particle Physics and Cosmology, Physics Faculty,
  M.V. Lomonosov Moscow State University, Leninskie Gory 1-2, 119991
  Moscow, Russia}
\emailAdd{$^1$ageeva@inr.ac.ru, $^2$stepanov.ma23@physics.msu.ru}

\abstract{
To what extent can primordial non-Gaussianity be reconstructed from flat-space scattering amplitudes? We address this question within the boostless cosmological bootstrap for power-law inflation in cubic Horndeski gravity. Although the leading total-energy singularity and soft consistency relations do not generally determine the bispectrum uniquely, we show that the background dynamics isolate a single cubic interaction enhanced in the small-sound-speed regime. Its derivative structure fixes the momentum dependence, while a single flat-space amplitude determines the overall normalization. The EFT analysis singles out a unique enhanced momentum structure, whose coefficient is subsequently fixed by the flat-space amplitude limit. This allows us to reconstruct the leading scalar bispectrum without evaluating the full set of cosmological time integrals. Our predictions agree with existing direct calculations, illustrating how effective field theory and the cosmological bootstrap can jointly constrain primordial non-Gaussianity beyond the total-energy limit.
}

\begin{document}
\maketitle

\section{Introduction}
\label{sec:intro}

One of the central challenges in modern cosmology is to identify new theoretical consistency conditions and observational constraints that can narrow the vast landscape of cosmological models and ultimately single out the model that best describes our Universe. Alongside conventional approaches based on cosmological perturbation theory and effective field theory, a number of complementary frameworks have emerged for probing the physics of the early Universe. These include the cosmological bootstrap~\cite{ArkaniHamed:2018kmz,Baumann:2022jpr,Pajer:2020wxk}, cosmological collider physics~\cite{Arkani-Hamed:2015bza}, geometric approaches based on cosmological polytopes~\cite{Arkani-Hamed:2017fdk}, and the recently developed kinematic flow formalism~\cite{Arkani-Hamed:2023bsv}. Further developments involve positivity bounds on primordial correlation functions~\cite{deRham:2025mjh} and cosmological spectroscopy based on particle production in time-dependent backgrounds~\cite{Schmidt:2024zpg,SchmidtFloerchinger:2026}, the latter exhibiting interesting connections with the quantum-mechanical bootstrap~\cite{han2020,bhattacharya2021,Ageeva:2026spectroscopy}.
Constraints on the structure of three-point correlation functions provide a direct link to cosmological observations. These functions encode information about primordial non-Gaussianity, which can, in principle, be extracted from observations of the cosmic microwave background (CMB) and the primordial gravitational-wave background~\cite{Gao:2012ib,DeFelice:2013ar,Ageeva:2024ng,Ageeva:2026threepoints}.

The cosmological bootstrap relates the momentum dependence of these correlators to symmetries, locality and the singularities that emerge upon analytic continuation~\cite{ArkaniHamed:2018kmz,Baumann:2022jpr}. Of particular relevance to our analysis is the singularity that arises when the sum of the external energies vanishes. The coefficient of the leading singular term is determined by the flat-space scattering amplitude. Physical momentum triangles, however, correspond to configurations away from this singularity, where terms with lower-order poles can contribute at the same order in the couplings. This raises a question concerning primordial non-Gaussianity: under what conditions can a single amplitude determine the leading contribution for all momentum-triangle shapes?

We address this question within the framework of the boostless bootstrap~\cite{Pajer:2020wxk} and the effective field theory (EFT) of inflation~\cite{Cheung:2007st}. Soft theorems constrain two linear combinations of the coefficients of the scalar bispectrum. Individual terms in either combination may be large, provided that they nearly cancel in the sum. An analysis of the cubic action allows us to distinguish this possibility from the case in which none of the coefficients entering the soft relations is individually enhanced. This distinction is particularly important when the propagation speed of scalar perturbations is small. In this regime, a contribution invisible to the leading total-energy pole may be comparable to the contribution fixed by the amplitude.

We study a power-law inflationary branch conformally related to a nonsingular cosmological model in Horndeski theory~\cite{Ageeva:2022qxv,Ageeva:2024ng}. On this branch, the same background identity eliminates the enhancement of two cubic operators and fixes the relative sign of the terms that survive in the coefficient of the third operator. We show that the remaining interaction admits a unique momentum polynomial. Using the ultraviolet-limit relation~\cite{Pajer:2020wxk,Stepanov:UV}, we then determine its normalization from a single flat-space vertex. Throughout, we work at tree level and to leading order in the slow-variation parameters. We choose the initial state defined by positive-frequency modes and consider the curvature perturbation $\zeta$ at late times. We use the superscript or subscript ``$\hard$'' to denote the part of the dimensionless shape function proportional to $c_s^{-2}$ at fixed momentum ratios.

The paper is organized as follows. In section~\ref{sec:data}, we present the bootstrap constraints and the power-law background solution. In section~\ref{sec:eft}, we isolate the enhanced interaction directly from the reduced action. In section~\ref{sec:shape}, we determine the momentum dependence of the corresponding contribution to the bispectrum up to a single coefficient. In section~\ref{sec:uv}, we compute this coefficient from the flat-space amplitude. In section~\ref{sec:comparison}, we present the resulting expression for the nonlinearity parameter and compare it with the direct calculation. We conclude in section~\ref{sec:conclusion}.

\section{Bootstrap constraints and the power-law inflation}
\label{sec:data}

Following the bootstrap construction of ref.~\cite{Pajer:2020wxk}, we introduce the basis of elementary symmetric polynomials in the momenta $k_a=|\mathbf k_a|,a=\overline{1,3}$,
\[
 K=k_1+k_2+k_3,\qquad e_2=k_1k_2+k_2k_3+k_3k_1,\qquad e_3=k_1k_2k_3 .
\]
Consider rational contributions from manifestly local contact interactions with total-energy poles of at most third order. The most general bispectrum ansatz within this truncation is then
\begin{equation}
 \begin{aligned}
 B_\zeta&=\frac{\mathcal N_\zeta}{e_3^3K^3}\,\mathcal P_6,
 \quad \mathcal N_\zeta=(2\pi)^4\mathcal P_\zeta^2,\\
 \mathcal P_6&=P_0e_3^2+P_1Ke_2e_3+P_2K^2e_2^2+P_3K^3e_3+P_4K^4e_2+P_6K^6 .
 \end{aligned}
 \label{eq:basis}
\end{equation}
Note that, for fixed nonzero $e_3$, the coefficient of $K^{-3}$ is determined solely by $P_0$. The term proportional to $P_1$, for example, has a second-order pole and therefore does not contribute to the leading total-energy singularity.

Let $P_i^{\hard}=\alpha_i/c_s^2$. Since the spectral tilt has no enhanced component, the Maldacena soft consistency relations \cite{Maldacena:2002vr} for a single-field model become homogeneous at the first two orders in the soft-momentum expansion,
\begin{equation}
 \begin{aligned}
 \alpha_2+4\alpha_4+16\alpha_6&=0,\\
 \alpha_1+7\alpha_2+4\alpha_3+20\alpha_4+48\alpha_6&=0 .
 \end{aligned}
 \label{eq:soft}
\end{equation}
These constraints leave four independent directions in coefficient space. Even after fixing $\alpha_0$, three independent directions remain. For example, the deformation
\[
 \delta\mathcal P_6\ \propto\ Ke_2e_3-\tfrac14 K^3e_3
\]
satisfies both relations and leaves the coefficient of the third-order pole unchanged, while modifying the equilateral bispectrum. It is precisely this ambiguity that necessitates an analysis of the EFT before applying the amplitude rule.

We adopt the Einstein-frame description of our bouncing cosmological model given in refs.~\cite{Ageeva:2022qxv,Ageeva:2024ng}, and described by the action
\[
 S=\int\dd^4x\,\sqrt{-g}\,
 \left[G_2(\phi,X)-G_3(\phi,X)\Box\phi+\frac{\mpl^2}{2}R\right],
 \qquad X=-\tfrac12 g^{\mu\nu}\partial_\mu\phi\,\partial_\nu\phi .
\]
In the units adopted for the model, the reduced Planck mass is set to unity. In these units, the functions $G_2$ and $G_3$ take the form
\begin{equation}
 \begin{aligned}
 G_2&=\frac{c_2}{\hat g}e^{-2(\mu-1)\phi}
 -\kappa\frac{e^{(1-\mu)\phi}}{(\hat g)^{1/2}}\sqrt{2X}
 +6\mu(2-\mu)X,\\
 G_3&=(\mu-1)\ln(X),\qquad
 \kappa=c_3(1+2\mu)-d_2 .
 \end{aligned}
 \label{eq:model}
\end{equation}
 We explicitly restore $\mpl$ in the action for perturbations. On the branch with $\mu>1$ and $0<\chi<1$, we have
\[
 H=\frac{\mu-\chi}{(\mu-1)t},\qquad
 \phi=\frac{1}{\mu-1}\ln\!\left[\frac{(\mu-1)t}{(\hat g)^{1/2}}\right],
 \qquad X_0=\frac{1}{2(\mu-1)^2t^2}.
\]
The normalization of the physical scalar mode is fixed by the quadratic action,
\begin{equation}
 S_2=\int\dd t\,\dd^3x\,a^3 Q
 \left[\dot\zeta^2-\frac{c_s^2}{a^2}(\partial_i\zeta)^2\right],
 \qquad Q=\mathcal G_S,\qquad \epsilon_s=\frac{Qc_s^2}{\mpl^2}.
 \label{eq:quadratic}
\end{equation}
In these conventions, the late-time power spectrum and the overall normalization factor in eq.~\eqref{eq:basis} are given by
\begin{equation}
 \mathcal P_\zeta=\frac{H^2}{8\pi^2 Qc_s^3},
 \qquad
 \mathcal N_\zeta=\frac{H^4}{4Q^2c_s^6}.
 \label{eq:power}
\end{equation}
We define $\epsilon=-\dot H/H^2$ and $\delta_{G_3X}=\dot\phi XG_{3X}/(\mpl^2H)$. The background quantities and the scalar sound speed obey the relations~\cite{Ageeva:2024ng}
\begin{equation}
 \epsilon=\delta_{G_3X}=\frac{\mu-1}{\mu-\chi},
 \qquad \epsilon_s=\epsilon+\delta_{G_3X}=2\epsilon,
 \qquad c_s^2=\frac23(\mu-1)(1-\chi).
 \label{eq:branch}
\end{equation}
In particular, at fixed $\chi$, the kinetic coefficient remains finite as $\mu$ approaches unity. Taking into account the relation between the model parameters and the scalar spectral index, we obtain
\[
 \frac{Q}{\mpl^2}=\frac{3}{(\mu-\chi)(1-\chi)},\qquad
 \mu-1=\frac{1-n_s}{2}(1-\chi),\qquad
 c_s^2=\frac{1-n_s}{3}(1-\chi)^2 .
\]
Thus, any enhancement of the normalized bispectrum originates in the interactions.

\section{Isolating the enhanced interaction in the EFT}
\label{sec:eft}

As a preliminary estimate, it is useful to expand $G_2$ in unitary gauge, where $X=X_0(1-\delta g^{00})$. Factoring out $1/2!$ and $1/3!$, we obtain the coefficients of the second and third powers of $\delta g^{00}$,
\[
 M_{2,G_2}^4=X_0^2G_{2XX},\qquad
 M_{3,G_2}^4=-X_0^3G_{2XXX}=\tfrac32 M_{2,G_2}^4 .
\]
The latter equality follows from the square-root dependence on $X$ in eq.~\eqref{eq:model}. We restore the Goldstone field $\pi$ by performing a time shift. The terms with three derivatives in this sector then take the form~\cite{Cheung:2007st}
\[
 \frac{\mathcal L^{(3)}_{\pi,G_2}}{a^3}
 =\left(2M_{2,G_2}^4-\tfrac43 M_{3,G_2}^4\right)\dot\pi^3
 -2M_{2,G_2}^4\dot\pi\,\frac{(\partial_i\pi)^2}{a^2}.
\]
The coefficient of $\dot\pi^3$ vanishes. Inferring the bispectrum shape solely from the remaining gradient vertex would, however, neglect the mixing between scalar and metric perturbations induced by the $G_3$ term. We therefore match the EFT to the bootstrap at the level of the reduced action for $\zeta$, in which the constraint equations for the lapse and shift have already been solved.

We express the cubic Horndeski action in a basis of five operators~\cite{Gao:2012ib,DeFelice:2013ar}. Introducing an auxiliary potential defined by $\partial^2\mathcal X=Q\dot\zeta$, we obtain
\begin{equation}
 \begin{aligned}
 S_3=\int\dd t\,\dd^3x\,a^3\Big[&
 \mpl^2\tc{1}\zeta\dot\zeta^2+
 \frac{\mpl^2}{a^2}\tc{2}\zeta(\partial_i\zeta)^2+\\+&\mpl\tc{3}\dot\zeta^3+\tc{4}\dot\zeta\,\partial_i\zeta\,\partial_i\mathcal X
 +\frac{\tc{5}}{\mpl^2}\partial^2\zeta(\partial_i\mathcal X)^2\Big].
 \end{aligned}
 \label{eq:reduced}
\end{equation}
To compare the first three vertices in a common normalization, we factor out the overall coefficient of the quadratic action and introduce the dimensionless coefficients
\[
 b_1=\frac{\mpl^2\tc{1}}{Q},\qquad
 b_2=\frac{\mpl^2\tc{2}}{Qc_s^2},\qquad
 b_3=\frac{H\mpl\tc{3}}{Q}.
\]
After factoring out $a^3Q$, these coefficients multiply $\zeta\dot\zeta^2$, $c_s^2\zeta(\partial_i\zeta)^2/a^2$ and $\dot\zeta^3/H$, respectively. The factor of $c_s^2$ in the second operator accounts for the scaling of spatial derivatives at sound-horizon crossing, when $k/a$ is of order $H/c_s$.

For constant $G_4$ and vanishing $G_5$, we define
\[
 \lambda_{3X}=\frac{XG_{3XX}}{G_{3X}},\qquad
 \Delta_6=(1+\lambda_{3X})\delta_{G_3X},\qquad
 \Delta_7=\Delta_8=\delta_{G_3X},\qquad
 r=\frac{\Delta_7}{\epsilon_s}.
\]
The quantities $\Delta_i$ correspond to the combinations $\delta C_i$ of ref.~\cite{DeFelice:2013ar}. In our normalization, the leading-order coefficients of the cubic action are
\begin{equation}
 \begin{aligned}
 b_1=-3b_2,\qquad b_2=\frac{1-2r}{c_s^2}-1,\qquad
 b_3=\frac{1-4r}{c_s^2}-1-\frac{2\lambda}{\Sigma}
       +\frac{4\Delta_6}{\epsilon_s}.
 \end{aligned}
 \label{eq:bi}
\end{equation}
Here, $\lambda/\Sigma$ denotes the standard ratio of cubic and quadratic combinations of kinetic coefficients. We will only need its numerator. In the model~\eqref{eq:model}, the two contributions to the numerator vanish separately by virtue of the identities
\[
 \begin{aligned}
 3X^2G_{2XX}+2X^3G_{2XXX}&=0,\\
 XG_{3X}+5X^2G_{3XX}+2X^3G_{3XXX}
 &=(\mu-1)(1-5+4)=0 .
 \end{aligned}
\]
The logarithmic dependence of $G_3$ on $X$ also implies $\lambda_{3X}=-1$. Combining this result with the relations~\eqref{eq:branch}, we find
\[
 \lambda=0,\qquad \Delta_6=0,\qquad r=\tfrac12 .
\]
The crucial distinction is between the factors $1-2r$ and $1-4r$ in eq.~\eqref{eq:bi}: the former vanishes, whereas the latter equals $-1$. Hence, at the order under consideration,
\[
 b_1=3,\qquad b_2=-1,\qquad b_3=-1-\frac{1}{c_s^2}.
\]

In the two remaining operators of the action~\eqref{eq:reduced}, the inverse Laplacians entering the definition of $\mathcal X$ precisely compensate the momentum powers introduced by spatial derivatives. At fixed momentum ratios, the corresponding dimensionless coefficients are therefore $\tc{4}$ and $Q\tc{5}/\mpl^2$. At the order under consideration, we obtain
\[
 \tc{4}=\frac{-2\epsilon_s+6\Delta_8}{c_s^2}
       =\frac{\epsilon_s}{c_s^2},\qquad
 \tc{5}=\frac{\epsilon_s-4\delta_{G_3X}}{4}
       =-\frac{\epsilon_s}{4}.
\]
Both coefficients remain bounded. Isolating the terms that scale as $c_s^{-2}$ after normalization by the quadratic action, we obtain
\begin{equation}
 S_3^{\hard}=-\int\dd t\,\dd^3x\,a^3\frac{Q}{Hc_s^2}\dot\zeta^3 .
 \label{eq:enh}
\end{equation}
We have thus reduced the enhanced part of the action to a single vertex, using only the background solution and the coefficients of the action. We now determine the direction in bootstrap coefficient space associated with this vertex.

\section{Momentum dependence of the enhanced bispectrum}
\label{sec:shape}

Consider the contact vertex in the action~\eqref{eq:enh}. The linear mode equation follows from the quadratic action~\eqref{eq:quadratic}. We normalize its positive-frequency solution $u_k(\eta)$ to unity at late times. At leading order, this gives
\[
 \mathcal K_k(\eta)\equiv \frac{u_k(\eta)}{u_k(0)}=(1+ic_sk\eta)e^{-ic_sk\eta},\qquad
 \partial_\eta\mathcal K_k(\eta)=c_s^2k^2\eta\,e^{-ic_sk\eta}.
\]
Crucially, the terms linear in $k$ cancel upon differentiation. Each differentiated external leg therefore supplies a factor of the square of its momentum. After factoring out the three late-time two-point functions, the momentum dependence of the vertex takes the form
\[
 \prod_{a=1}^3\partial_\eta\mathcal K_{k_a}(\eta)
 =c_s^6\eta^3 e_3^2\,e^{-ic_sK\eta}.
\]
The remaining factor $a\,\dd\eta$, arising from the integration measure and the three cosmic-time derivatives, depends only on time. The momenta enter the exponential exclusively through $K$. Consequently, the coefficient multiplying $e_3^2$ cannot depend separately on $e_2$ or $e_3$.

In terms of the polynomial ansatz, this implies that the numerator in eq.~\eqref{eq:basis} must be divisible by $k_a^2$ for every external leg. Since $e_3^2$ already has degree six, the quotient must be constant. Scale invariance fixes the remaining dependence on the total energy. We thus obtain
\begin{equation}
 \mathcal P_6^{\hard}=P_0^{\hard}e_3^2,\qquad
 B_\zeta^{\hard}=\frac{\mathcal N_\zeta P_0^{\hard}}{e_3K^3}.
 \label{eq:shape}
\end{equation}
There is therefore no room for additional lower-order poles in the enhanced bispectrum. In particular, the second-order-pole deformation discussed in section~\ref{sec:data} is incompatible with the momentum factors supplied by the vertex. We have thus established the bispectrum shape without evaluating the time integral. It remains to determine the sign and normalization of the resulting expression.

\section{Normalization from the flat-space amplitude}
\label{sec:uv}

\subsection{The ultraviolet relation for arbitrary sound speed}

The total-energy limit is reached by analytically continuing the external energies. When all modes propagate at the same speed, the total energy is $c_s K$. To make it vanish, we analytically continue the $k_a$ while keeping their product nonzero. This limit is distinct from the soft limit, in which one of the physical momenta tends to zero \cite{Goodhew:2020hob}.

We present the ultraviolet-limit relation derived in ref.~\cite{Stepanov:UV}, retaining its explicit dependence on the sound speed, and clarify the conventions for external-leg normalization. Let $B_n$ denote the connected equal-time correlator with the spatial momentum-conserving delta function stripped off, and let $N$ denote the number of derivatives in the contact interaction. We set $k_T=\sum_a k_a$ and define
\[
 p=N+n-3,\qquad \rho=\frac{1-\chi}{\mu-\chi}.
\]
For $p>0$, the leading singular term of the correlator at the observation time $\eta_0$ is given by
\begin{equation}
 \begin{aligned}
 B_n\big|_{\rm pole}
 =2(-1)^n H^{2n+N-4}(p-1)!\operatorname{Re}\!
 \left[
 \frac{i\,A'_n(c_s)}{(-ic_sk_T)^p}
 \prod_{a=1}^{n}
 \frac{\rho^2}{Q}\,\frac{i+c_sk_a\eta_0}{2k_a^2}
 \right].
 \end{aligned}
 \label{eq:uv}
\end{equation}
The prime on $A'_n$ indicates that the momentum-conserving delta function has been stripped off. The amplitude normalization is matched to the external-leg factors in eq.~\eqref{eq:uv}; we specify it explicitly below. According to the relations~\eqref{eq:branch}, the power-law solution satisfies $\rho=1-\epsilon$. We take the late-time limit $\eta_0\to0$ and set $\rho$ to unity at the order under consideration.

For a vertex involving three fields and three derivatives, we have $p=3$. Substituting these values into eq.~\eqref{eq:uv} and using $(-i)^3=i$, we find
\begin{equation}
 \left.K^3 B_\zeta^{\hard}\right|_{K=0}
 =-\frac{H^5}{2Q^3c_s^3 e_3^2}
 \left.\operatorname{Im}A'_3(c_s)\right|_{K=0}.
 \label{eq:rule3}
\end{equation}
The left-hand side is the coefficient of the third-order pole. The right-hand side is evaluated on the energy-conserving locus reached by analytic continuation.

\subsection{External-leg normalization and the cubic vertex}

To fix the normalization in eq.~\eqref{eq:rule3}, we match it to the amplitude rule for unit propagation speed~\cite{Pajer:2020wxk,Goodhew:2020hob}. In a local patch, we set $a(t_\star)=1$. On time intervals short compared with $H^{-1}$, the background coefficients can be treated as constant. The transformation
\[
 \mathbf y=\frac{\mathbf x}{c_s},\qquad
 v(t,\mathbf y)=c_s^{3/2}\sqrt{2Q}\,\zeta(t,c_s\mathbf y),\qquad
 \mathbf p_a=c_s\mathbf k_a
\]
brings the kinetic term into canonical form with unit propagation speed. We define $K_p=\sum_a p_a=c_sK$ and $E_p=\prod_a p_a=c_s^3e_3$. In momentum space, we have
\[
 \zeta_{\mathbf k}=\frac{c_s^{3/2}}{\sqrt{2Q}}\,v_{\mathbf p},\qquad
 \delta^{(3)}\!\left(\sum_a\mathbf p_a\right)
 =c_s^{-3}\delta^{(3)}\!\left(\sum_a\mathbf k_a\right).
\]
After stripping off the delta function, the bispectra are related by
\[
 B_\zeta(k_1,k_2,k_3)=
 \frac{c_s^{3/2}}{(2Q)^{3/2}}B_v(p_1,p_2,p_3).
\]
For a third-order pole, the amplitude rule in canonical normalization gives
\[
 \left.K_p^3 B_v\right|_{K_p=0}
 =-\frac{H^5}{2E_p^2}
 \left.\operatorname{Re}\!\left(i^3 A_{3,v}^{\rm flat}\right)\right|_{K_p=0}.
\]
Using $\operatorname{Re}(i^3 A)=\operatorname{Im}A$, we return to the variable $\zeta$ and compare the resulting expression with eq.~\eqref{eq:rule3}. With the same phase convention, the amplitudes are related by
\begin{equation}
 A'_3(c_s)=
 \frac{Q^{3/2}}{2^{3/2}c_s^{9/2}}\,A_{3,v}^{\rm flat}(c_s\mathbf k_a).
 \label{eq:conversion}
\end{equation}
The prefactor in this expression accounts for the Fourier-transform measure, the momentum-conserving delta function and the powers of $c_s$ in the energy denominator. It is independent of the cubic coupling.

In the same coordinates, the action~\eqref{eq:enh} yields the local Lagrangian density
\[
 \mathcal L_{\rm loc}
 =\tfrac12\left[\dot v^2-(\mathbf\nabla_y v)^2\right]
 +\frac{g_v}{3!}\dot v^3,\qquad
 g_v=-\frac{3}{Hc_s^{7/2}\sqrt{2Q}} .
\]
The factor of $1/3!$ compensates for the permutations of the three identical external legs. In the phase convention adopted for the amplitude rule, each time derivative acting on an external leg supplies a factor of $i\omega_a$. Upon analytic continuation, the on-shell conditions are $\omega_a=p_a$ and $\sum_a\omega_a=0$. The only flat-space amplitude required for our analysis is
\[
 A_{3,v}^{\rm flat}=-i g_v E_p
 =\frac{3i\,e_3}{H\sqrt{2Q}\,c_s^{1/2}} .
\]
Equation~\eqref{eq:conversion} then implies
\[
 A'_3(c_s)=\frac{3iQ}{4Hc_s^5}\,e_3 .
\]
Substituting this amplitude into eq.~\eqref{eq:rule3}, we obtain
\[
 \left.K^3 B_\zeta^{\hard}\right|_{K=0}
 =-\frac{3H^4}{8Q^2c_s^8 e_3}.
\]
The dependence on all three momenta has already been established in eq.~\eqref{eq:shape}. The coefficient just obtained is therefore sufficient to reconstruct the enhanced bispectrum for physical momentum triangles. Using the power-spectrum normalization~\eqref{eq:power}, we find
\begin{equation}
 \begin{aligned}
 B_\zeta^{\hard}(k_1,k_2,k_3)
 &=-\frac{3H^4}{8Q^2c_s^8}\frac{1}{e_3K^3},\\
 (P_0,P_1,P_2,P_3,P_4,P_6)^{\hard}
 &=-\frac{3}{2c_s^2}(1,0,0,0,0,0).
 \end{aligned}
 \label{eq:vector}
\end{equation}
The two remaining inverse powers of $c_s$ in the coefficient vector quantify the enhancement of the bispectrum relative to the square of the power spectrum.

\section{Non-Gaussianity at physical momenta}
\label{sec:comparison}

We define the shape function $\mathcal A_\zeta$, which has the dimension of momentum cubed, and the configuration-dependent nonlinearity parameter by
\[
 B_\zeta=\frac{\mathcal N_\zeta}{e_3^3}\mathcal A_\zeta,\qquad
 \fnl(k_1,k_2,k_3)=\frac{10}{3}
 \frac{\mathcal A_\zeta(k_1,k_2,k_3)}{\sum_a k_a^3}.
\]
It then follows from eq.~\eqref{eq:vector} that, for any fixed momentum-triangle shape,
\begin{equation}
 \mathcal A_\zeta^{\hard}=-\frac{3}{2c_s^2}\frac{e_3^2}{K^3},
 \qquad
 \fnl^{\hard}(k_1,k_2,k_3)
 =-\frac{5}{c_s^2}\frac{e_3^2}{K^3\sum_a k_a^3}.
 \label{eq:fnl}
\end{equation}
For the squeezed configuration $(k,k,q)$, in the limit $q/k\to 0$, the enhanced contribution is quadratically suppressed,
\[
 \fnl^{\hard}(k,k,q)
 =-\frac{5}{16c_s^2}\left(\frac{q}{k}\right)^2
 +\oo\!\left(\frac{q^3}{c_s^2 k^3}\right).
\]
This behavior follows directly from the quadratic dependence of the numerator on the soft momentum. In coefficient space, every term in both combinations in eq.~\eqref{eq:soft} vanishes individually. The usual squeezed-limit contribution fixed by the spectral tilt lies outside the enhanced sector.

For the equilateral configuration $(k,k,k)$ and the flattened (enfolded) configuration $(k,k/2,k/2)$, eq.~\eqref{eq:fnl} yields
\[
 \fnl^{\rm equil,\hard}=-\frac{5}{81c_s^2},\qquad
 \fnl^{\rm enfold,\hard}=-\frac{1}{32c_s^2}.
\]
For comparison, we quote the results of the direct calculation in Ref.~\cite{DeFelice:2013ar,Ageeva:2024ng}. In our conventions, eqs.~(46) and~(49) of that work read
\[
 \fnl^{\rm equil,lead}=\frac{85}{324}-\frac{5}{81c_s^2},
 \qquad
 \fnl^{\rm enfold,lead}=\frac{1}{32}-\frac{1}{32c_s^2}.
\]
In both configurations, the coefficients of $c_s^{-2}$ agree in magnitude and sign. The finite terms in these expressions lie beyond the scope of our reconstruction. The ratio of the enhanced contributions in the flattened and equilateral configurations is $81/160$. This ratio provides a check of the momentum dependence independently of the overall normalization fixed by the amplitude.

\section{Conclusion}
\label{sec:conclusion}

On the power-law branch of Horndeski theory, only one interaction remains enhanced. The mixing between scalar and metric perturbations fixes $r=1/2$, eliminating the enhancement of both operators containing an undifferentiated $\zeta$. The remaining vertex in the action~\eqref{eq:enh} supplies two powers of each external momentum. Their total degree exhausts the degree of the numerator in the bootstrap ansatz. The entire enhanced contribution therefore lies along the $P_0$ direction in coefficient space. This explains why the soft consistency relations are satisfied without cancellations between large coefficients.

Once the bispectrum shape has been established, a single flat-space amplitude suffices to determine its sign and normalization. The resulting expression~\eqref{eq:fnl} reproduces the enhanced terms of the direct calculation in the equilateral and flattened configurations. In a different effective field theory, the crucial question is whether two admissible shapes of the enhanced contribution can share the same leading pole with the same coefficient. If so, their difference is invisible to the flat-space amplitude, and additional information is required to predict the bispectrum at physical momenta.

\acknowledgments

This work was supported by the Russian Science Foundation under grant No.~26-72-00152.

\end{document}